\documentclass[10pt,letterpaper]{article}
\usepackage[margin=1in]{geometry}
\usepackage[T1]{fontenc}
\usepackage{lmodern}
\usepackage{microtype}
\usepackage{amsmath,amssymb,amsthm,mathtools}
\usepackage{enumitem}
\usepackage{xcolor}
\usepackage{tikz}
\usetikzlibrary{arrows.meta,positioning,calc,decorations.pathmorphing}

\definecolor{linkblue}{RGB}{31,78,140}
\definecolor{navy}{RGB}{33,52,92}
\definecolor{Ared}{RGB}{178,58,46}
\definecolor{tealc}{RGB}{18,112,112}
\definecolor{cutred}{RGB}{186,48,40}

\usepackage[colorlinks=true,linkcolor=linkblue,citecolor=linkblue,urlcolor=linkblue]{hyperref}

\newtheorem{theorem}{Theorem}
\newtheorem{lemma}[theorem]{Lemma}
\newtheorem{corollary}[theorem]{Corollary}
\theoremstyle{remark}

\newcommand{\cC}{\mathcal{C}}
\newcommand{\LDP}{\textup{\textsc{Longest Directed Path}}}
\newcommand{\dist}{\operatorname{dist}}
\newcommand{\step}[1]{\par\smallskip\noindent\textit{#1.}\enspace}
\newcommand{\etalchar}[1]{$^{#1}$}

\newcounter{note}[section]

\title{\textbf{Breaking the Logarithmic Barrier\\for Longest Directed Path}}
\author{Nicolaos Matsakis\thanks{Work partially done when the first author was a postdoc at Charles University in Prague and at Reykjavik University.}\\{\small TU Dresden}\\{\small\texttt{nickmatsakis@gmail.com}}
\and Pavel Veselý\thanks{This work was supported by Czech Science Foundation project 24-10306S and by Center for
Foundations of Modern Computer Science (Charles Univ. project UNCE 24/SCI/008)}\\{\small Computer Science Institute of Charles University}\\{\small\texttt{vesely@iuuk.mff.cuni.cz}}}
\date{}

\begin{document}
\maketitle

\begin{abstract}
We present a deterministic polynomial-time algorithm that, given an $n$-vertex directed graph containing a path of length at least $n^{\varepsilon}$ for a fixed $\varepsilon > 0$, finds a path of length $\Omega(\log^2 n / \log\log n)$, improving almost quadratically upon the $\Omega(\log n)$ guarantee of color-coding by Alon, Yuster and Zwick~\cite{AYZ95}. This matches the guarantee previously obtained only for Hamiltonian digraphs of bounded outdegree by Björklund, Husfeldt and Khanna~\cite{BHK04}. More generally, given a start vertex $s$, our algorithm finds a path from $s$ of length $\Omega(\min\{L, \log n\, \log(L+1)/\log\log n\})$, where $L$ is the length of a longest path starting at $s$.
Consequently, we improve the best known approximation ratio for \LDP{} from $O(n/\log n)$ to $O(n \log\log n / \log^2 n)$.

Our main tool is a family $\cC$ of total size $O(n\log n)$ consisting of the set of vertices reachable from $s$ and the strongly connected components of intervals in a recursive bisection of a DFS preorder. Unless we directly find a path of length at least $B^2$ for $B=\lceil\log n\rceil$, the family $\cC$ has the following property: for every $C\in\cC$ and every set $A\subseteq C$ of $B$ vertices, every path in $C\setminus A$ can be partitioned into polylogarithmically many segments, each contained in a set of $\cC$ that lies within $C\setminus A$. For each $C\in\cC$ and $x\in C$, our dynamic program searches for paths in $C$ from $x$ of length at least $B$ that first enter a smaller set $D\in\cC$ at their last vertex $y$. Whenever it finds such a path, it appends the path stored for $(D,y)$ and keeps the longest result. If $L\ge B$ and the returned path has fewer than $B^2$ edges, taking $A$ to be the first $B$ vertices of an optimal path in each subproblem yields a chain of $\Omega(\log L/\log\log n)$ transitions into subproblems, each gaining at least $B$ edges while losing at most a polylogarithmic factor in the optimum.
\end{abstract}

\section{Introduction}\label{sec:intro}

In \LDP{} we seek a simple directed path of maximum possible length in a digraph $G=(V,E)$ with $n=|V|\ge4$ vertices. This problem, like 
graph coloring or maximum independent set, is one of the hardest to approximate, due to NP-hardness of obtaining a truly sublinear
approximation, i.e., a ratio of $n^{1-\varepsilon}$ for a fixed $\varepsilon>0$~\cite{BHK04}. To the best of our knowledge, we give the first asymptotic improvement over the $O(n/\log n)$ approximation ratio of color-coding~\cite{AYZ95} for general digraphs.
In fact, our ratio of $O(n \log\log n / \log^2 n)$ is almost tight
under the Satisfiability Hypothesis~\cite{SH90}, which shows that no deterministic polynomial-time algorithm achieves a ratio of $O(n/\log^{2+\varepsilon} n)$ for any fixed $\varepsilon>0$.
Our main result is the following. 

\begin{theorem}\label{thm:main}
For a given start vertex $s\in V$ and every integer $B\ge\lceil\log_2 n\rceil$, a deterministic algorithm running in time $2^{O(B)}n^{O(1)}$ finds a simple directed path from $s$ of length
\[
\Omega\biggl(\min\biggl\{L,\ \frac{B\log(L+1)}{\log B}\biggr\}\biggr)\,,
\]
where $L$ is the maximum number of edges in a simple directed path from~$s$. 
\end{theorem}

With $B=\lceil\log n\rceil$, we try every start in polynomial time and keep the longest path returned.
For an optimal start, $L$ is the global optimum and $\log(L+1)\ge L\log(n)/(n-1)$ by concavity.

\begin{corollary}\label{cor:main}
A deterministic polynomial-time algorithm finds a simple directed path of length
\[
\Omega\biggl(\min\biggl\{L^\ast,\ \frac{\log n\,\log(L^\ast+1)}{\log\log n}\biggr\}\biggr)\,,
\]
where $L^\ast$ is the longest directed path length in the graph. 
Thus, \LDP{} has a deterministic polynomial-time $O(n\log\log n/\log^2 n)$-approximation.
\end{corollary}

Color-coding~\cite{AYZ95} guarantees $\Omega(\min\{L,\log n\})$ edges in polynomial time. For $L\ge\log n$, our guarantee improves on this by a factor of order $\log(L+1)/\log\log n$, which is unbounded for $L=(\log n)^{\omega(1)}$.
For $L=n^{\Omega(1)}$, we match the $\Omega(\log^2 n/\log\log n)$ bound of Björklund, Husfeldt and Khanna~\cite{BHK04} whose adaptation of Vishwanathan's algorithm~\cite{V00} uses bounded outdegree to enumerate short prefixes and Hamiltonicity to turn a large reachable set into a long continuation. Our algorithm builds on the algorithm of~\cite{BHK04} but requires neither Hamiltonicity nor bounded outdegree.

We discuss the tightness of our result under complexity conjectures in Section~\ref{sec:lowerbounds}.



\paragraph{Overview.}
If $L<B$, we find an optimal path using the algorithm of~\cite{FLP18}. Hence, assume $L\ge B$. A DFS tree from $s$ of depth at least $B^2$ already gives a long-enough path since $B^2 \ge B\log(L+1)$ for $B \ge \log n$. Otherwise, our aim is to obtain a decomposition suitable for a dynamic programming (DP) algorithm.
The approach of ``either the DFS tree is deep, or the graph has a decomposition suitable for a DP computation'' is well-known and goes back to Bodlaender~\cite{Bod93}.

To construct the decomposition, we consider the DFS preorder and use the classical observation (e.g.~\cite{LT79}) that every path in the reachable subgraph crosses each cut of the DFS preorder $O(B^2)$ times. We recursively halve the preorder into a laminar family of intervals. Our family~$\cC$ consists of the reachable set and the strongly connected components of the subgraphs induced by these intervals. Unless we find a path of length $B^2$ from $s$, the following holds for every $C\in\cC$ and every $B$-vertex set $A\subseteq C$: Each path in $G[C\setminus A]$ splits into $B^{O(1)}$ segments, each in some $D\in\cC$ with $D\subseteq C\setminus A$ (Lemmas~\ref{lem:family} and~\ref{lem:segments}).

We then run a DP over $\cC$.
For each $C\in\cC$ and $x\in C$, we try every $D\in\cC$ with $D\subsetneq C$ and $x\notin D$, and every $y\in D$. We seek a path $P$ in $G[C]$ from $x$ of at least $B$ edges that first enters $D$ at its last vertex~$y$. Processing sets by increasing size lets us append the path already stored for $(D,y)$, which meets the prefix $P$ only at~$y$ (Section~\ref{sec:algorithm}).

At any state with stored length below $B^2$ and optimum at least $B$ edges, the analysis (Section~\ref{sec:analysis}) uses the first $B$ vertices of an optimal path to identify a successful transition into a DP subproblem (note that a different transition may have produced the stored path). This transition decreases the stored length by at least $B$ and loses at most a factor $B^{O(1)}$ in the optimum measured in vertices. If the root stores length $d<B^2$, at most $d/B$ such steps bring the optimum of the subproblem down to at most $B$ vertices. Thus $L+1\le B^{O(d/B)}$, giving $d=\Omega(B\log(L+1)/\log B)$.

Unlike in the Hamiltonian setting of~\cite{BHK04}, the subgraph reachable from the prescribed start vertex need not even be strongly connected. Our construction requires strong connectivity only locally, within the proper members of \(\mathcal C\). Lemma 6 ensures that these members capture sufficiently long segments of an optimal path after vertex deletions.

\section{Preliminaries}\label{sec:prelim}

All paths are simple and directed. Path lengths and tree depths count edges. Logarithms are binary. Write $G[X]$ for the subgraph induced by $X\subseteq V$. A \emph{segment} consists of consecutive vertices of a path and is nonempty. Fix an integer $B\ge\lceil\log n\rceil\ge2$. Since every path starting at $s$ consists entirely of vertices reachable from $s$, we may assume without loss of generality that every vertex is reachable from $s$, by deleting all unreachable vertices. We continue to use $G=(V,E)$ for the resulting digraph and $n$ for the original number of vertices, so that $|V|\le n$.

\begin{lemma}\label{lem:flp}
Given a digraph $H$ with at most $n+1$ vertices, distinct vertices $x,y$ of $H$, and an integer $k\ge1$, we can find an $x$--$y$ path with at least $k$ edges in $H$, or decide that none exists, in time $2^{O(k)}n^{O(1)}$.
\end{lemma}

\begin{proof}
Fomin et al.~\cite[Theorem~1]{FLP18} count vertices, so we use threshold $k+1$ to decide in deterministic time $2^{O(k)}n^{O(1)}$ whether such a path exists.
Their algorithm only decides, and we find a path by self-reduction. On a copy of $H$, consider the edges one by one, and delete an edge if an $x$--$y$ path with at least $k$ edges still exists without it. Deleting edges never creates paths, so every edge that is kept is used by every such path, at the moment it is kept and after all later deletions. Hence every $x$--$y$ path with at least $k$ edges in the final graph uses all of its edges, and the final edge set is exactly this path. This takes at most $1+|E(H)|$ calls.
\end{proof}

We need paths with \emph{at least} $k$ edges: in our application, every $x$--$y$ path that avoids a given vertex set may have far more than $k$ edges, so an algorithm for paths with exactly $k$ edges would not suffice.

\begin{lemma}\label{lem:short}
In time $2^{O(B)}n^{O(1)}$ we can decide whether $L\ge B$, and if $L<B$, find a path from $s$ of length $L$.
\end{lemma}

\begin{proof}
Add a new vertex $z$ and an edge from every vertex of $V$ to $z$. An $s$--$z$ path with at least $k$ edges exists if and only if $L\ge k-1$. Lemma~\ref{lem:flp} with $k=B+1$ decides whether $L\ge B$. If $L<B$, apply Lemma~\ref{lem:flp} with $k=B,B-1,\dots,1$ and stop at the first success, which occurs for $k=L+1$. The path found has $L+1$ edges, since a longer one contradicts the choice of $L$, and removing its last edge leaves a path from $s$ of length $L$. 
\end{proof}

\section{A family of strongly connected sets}\label{sec:family}

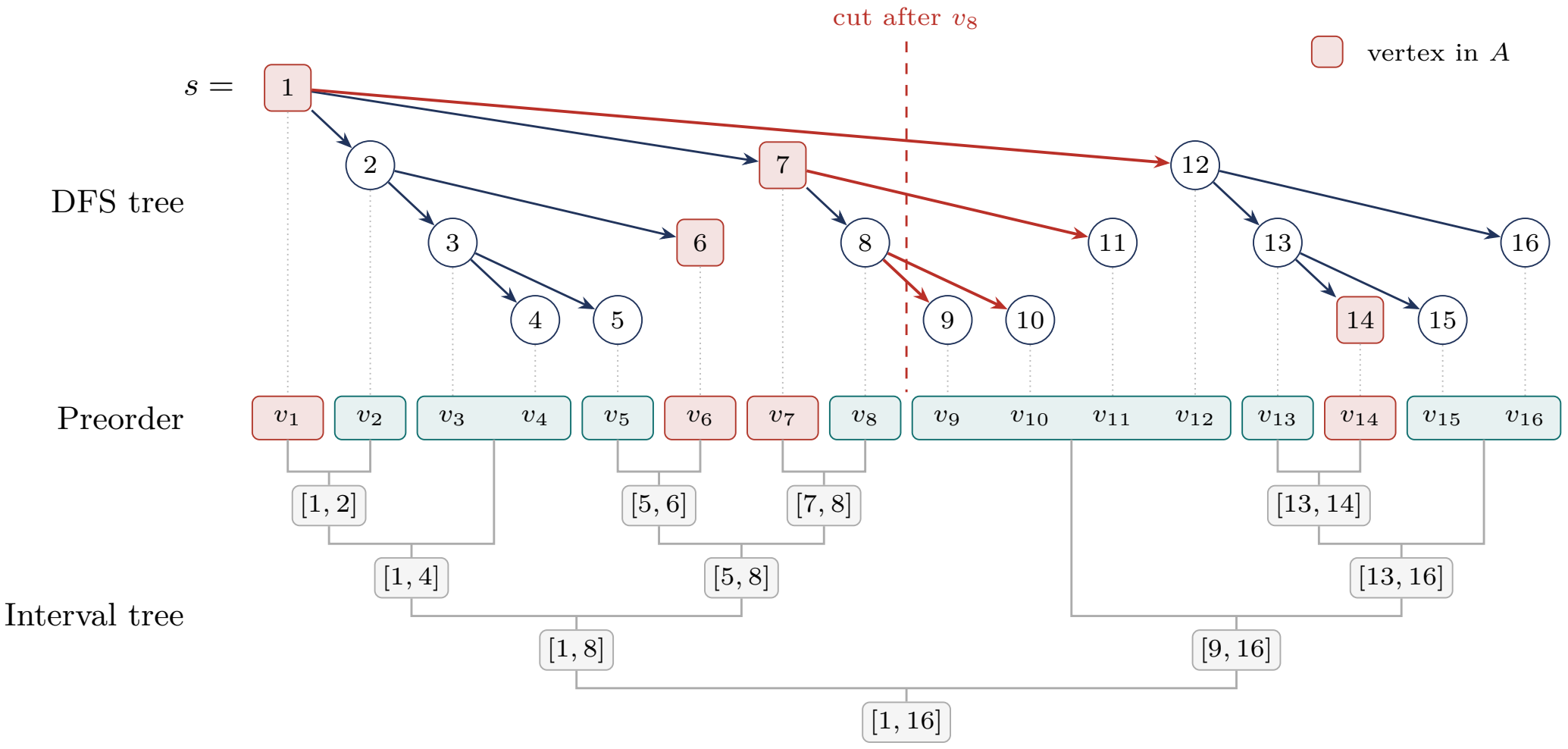
\begin{figure}[t]
\centering
\scalebox{0.90}{\begin{tikzpicture}[scale=1,x=0.8cm,y=1cm,>={Stealth[length=4.5pt,width=3.5pt]},
  tnode/.style={circle,draw=navy,fill=white,inner sep=0pt,minimum size=0.47cm,font=\scriptsize},
  anode/.style={rounded corners=2pt,draw=Ared,fill=Ared!14,inner sep=0pt,minimum size=0.45cm,font=\scriptsize},
  tedge/.style={->,navy,semithick},
  cedge/.style={->,cutred,thick},
  ibox/.style={draw=gray!65,fill=gray!8,rounded corners=2pt,inner sep=2pt,font=\scriptsize},
  conn/.style={gray!65,semithick},
]
\foreach \i/\d in {2/1,3/2,4/3,5/3,8/2,9/3,10/3,11/2,12/1,13/2,15/3,16/2}
  \node[tnode] (t\i) at ({\i-1},{-0.75*\d}) {\i};
\foreach \i/\d in {1/0,6/2,7/1,14/3}
  \node[anode] (t\i) at ({\i-1},{-0.75*\d}) {\i};
\node[left=2pt of t1,font=\small] {$s={}$};
\foreach \a/\b in {1/2,1/7,2/3,2/6,3/4,3/5,7/8,12/13,12/16,13/14,13/15}
  \draw[tedge] (t\a) -- (t\b);
\foreach \a/\b in {1/12,7/11,8/9,8/10}
  \draw[cedge] (t\a) -- (t\b);
\draw[cutred,dashed,semithick] (7.5,0.45) -- (7.5,-2.95);
\node[cutred,font=\scriptsize,above] at (7.5,0.45) {cut after $v_8$};
\node[anode,minimum size=0.3cm] (leg) at (12.6,0.35) {};
\node[right=3pt of leg,font=\scriptsize] {vertex in $A$};
\foreach \i in {1,...,16}
  \draw[gray!55,densely dotted] (t\i.south) -- ({\i-1},-2.99);
\foreach \f/\l in {2/2,3/4,5/5,8/8,9/12,13/13,15/16}
  \draw[draw=tealc,fill=tealc!10,rounded corners=2pt] ({\f-1-0.43},-3.41) rectangle ({\l-1+0.43},-2.99);
\foreach \f in {1,6,7,14}
  \draw[draw=Ared,fill=Ared!14,rounded corners=2pt] ({\f-1-0.43},-3.41) rectangle ({\f-1+0.43},-2.99);
\foreach \i in {1,...,16}
  \node[font=\scriptsize,inner sep=0pt] at ({\i-1},-3.2) {$v_{\i}$};
\foreach \n/\x in {1/0,2/1,3/2.5,4/4,5/5,6/6,7/7,8/9.5,9/12,10/13,11/14.5}
  \coordinate (g\n) at (\x,-3.41);
\node[ibox] (i12)   at (0.5,-4.05)  {$[1,2]$};
\node[ibox] (i56)   at (4.5,-4.05)  {$[5,6]$};
\node[ibox] (i78)   at (6.5,-4.05)  {$[7,8]$};
\node[ibox] (i1314) at (12.5,-4.05) {$[13,14]$};
\node[ibox] (i14)   at (1.5,-4.75)  {$[1,4]$};
\node[ibox] (i58)   at (5.5,-4.75)  {$[5,8]$};
\node[ibox] (i1316) at (13.5,-4.75) {$[13,16]$};
\node[ibox] (i18)   at (3.5,-5.45)  {$[1,8]$};
\node[ibox] (i916)  at (11.5,-5.45) {$[9,16]$};
\node[ibox] (i116)  at (7.5,-6.15)  {$[1,16]$};
\foreach \p/\y/\u/\v in {i12/-3.72/g1/g2,i56/-3.72/g4/g5,i78/-3.72/g6/g7,i1314/-3.72/g9/g10,i14/-4.42/i12.south/g3,i58/-4.42/i56.south/i78.south,i1316/-4.42/i1314.south/g11,i18/-5.12/i14.south/i58.south,i916/-5.12/g8/i1316.south,i116/-5.82/i18.south/i916.south}
  {\draw[conn] (\u) |- (\p.north |- 0,\y) -| (\v);
   \draw[conn] (\p.north) -- (\p.north |- 0,\y);}
\node[font=\small,anchor=east] at (-1.1,-1.1) {DFS tree};
\node[font=\small,anchor=east] at (-1.1,-3.2) {Preorder};
\node[font=\small,anchor=east] at (-1.1,-5.1) {Interval tree};
\end{tikzpicture}}
\caption{The construction of Section~\ref{sec:family} for $C=V$, $n=16$ and $B=4$; tree vertices are labeled by their positions in the DFS preorder. The four tree edges that cross the cut after $v_8$ from left to right (red) have only three tails, $v_1$, $v_7$ and $v_8$, which are the strict ancestors of $v_9$. The subtree of the interval tree \(T\) explored in the proof of Lemma 6 is drawn with its root \([1,16]\) at the bottom. Descendants of intervals disjoint from \(A\) are omitted. Splitting the nonsingleton intervals that meet $A=\{v_1,v_6,v_7,v_{14}\}$ makes ten cuts. Of the eleven final intervals, seven avoid $A$ and their SCCs belong to~$\cC$.}
\label{fig:intervals}
\end{figure}

A DFS from $s$ in $G$ visits all of $V$. Let $v_1,\dots,v_{|V|}$ be the DFS preorder, so $v_1=s$. Split the interval $[1,|V|]$ of positions into two consecutive intervals whose sizes differ by at most one, and recursively split both parts down to singletons. This gives a binary tree $T$ of intervals of height at most $\lceil\log n\rceil$, and the intervals at each depth of $T$ are disjoint. We identify an interval $I$ with the vertex set $\{v_i:i\in I\}$. Let $\cC$ consist of $V$ and of the vertex sets of the strongly connected components (SCCs) of $G[I]$ for all $I\in T$.

\begin{lemma}\label{lem:family}
The family $\cC$ can be computed in polynomial time and satisfies
$\sum_{C\in\cC}|C|=O(n\log n)$.
Moreover, $V\in\cC$, and $G[C]$ is strongly connected for
every $C\in\cC\setminus\{V\}$.
\end{lemma}

\begin{proof}
For each $I \in T$, the SCCs of $G[I]$ can be computed in
linear time, for instance, by Gabow's path-based
algorithm~\cite{Gab00}. Since $T$ has $O(n)$ nodes, the
family $\mathcal{C}$ can be computed in polynomial time.

For each $I \in T$, the SCCs of $G[I]$ partition $I$.
Since the intervals at each depth of $T$ are pairwise
disjoint, the total size of their SCCs is at most $|V|$
per depth. As $T$ has height at most $\lceil \log n \rceil$
and $V$ is additionally included in $\mathcal{C}$, we have $\sum_{C \in \mathcal{C}} |C|\leq |V| + \sum_{I \in T} |I|\leq (\lceil \log n \rceil + 2)|V|= O(n \log n)$.

Finally, $V \in \mathcal{C}$ by definition, and every
other member of $\mathcal{C}$ is the vertex set of an SCC
of $G[I]$ for some $I \in T$, and hence induces a strongly
connected subgraph.
\end{proof}

\begin{lemma}\label{lem:segments}
In polynomial time we can either find a path from $s$ of length at least $B^2$, or conclude that for every $C\in\cC$ and every $A\subseteq C$ with $|A|=B$, every path in $G[C\setminus A]$ can be partitioned into at most $4B^6$ segments, each contained in some $D\in\cC$ with $D\subseteq C\setminus A$.
\end{lemma}

\begin{figure}[!t]
\centering
\scalebox{0.90}{\begin{tikzpicture}[x=1pt,y=1pt,>={Stealth[length=4.5pt,width=3.5pt]},
  head/.style={anchor=west,inner sep=0pt,font=\small},
  key/.style={anchor=west,inner sep=0pt,font=\scriptsize},
  vertex/.style={circle,draw=navy,fill=white,inner sep=0pt,minimum size=0.47cm,font=\scriptsize},
  entry/.style={draw=Ared,fill=Ared!14},
  arc/.style={->,navy,semithick},
  extra/.style={->,navy!85,semithick,densely dashed},
  dfsprefix/.style={->,Ared,very thick},
  chosen/.style={->,tealc,very thick},
  area/.style={draw=tealc!55,fill=tealc!8,rounded corners=6pt,semithick},
  component/.style={text=tealc,inner sep=0pt,font=\small},
  contracted/.style={draw=tealc,fill=tealc!10,text=tealc,rounded corners=5pt,thick,
    minimum width=36pt,minimum height=22pt,font=\small},
]
\node[head] at (0,0) {(a)\quad DFS path to the source component};
\draw[dfsprefix] (329,0) -- (351,0);
\node[key] at (357,0) {DFS prefix from $s$};
\fill[navy!4,rounded corners=5pt] (226,-15) rectangle (456,-129);
\draw[gray!55,densely dashed,semithick] (226,-15) -- (226,-129);
\node[anchor=east,inner sep=0pt,font=\small] at (446,-29) {$I=[9,16]$};
\foreach \i/\level in {1/0,2/1,3/2,4/3,5/3,6/2,7/1,8/2,9/3,10/3,
                       11/2,12/1,13/2,14/3,15/3,16/2}
  \node[vertex] (t\i) at ({16+28*(\i-1)},{-32-27*\level}) {\i};
\node[vertex,entry] (t12) at (t12) {12};
\foreach \p/\q in {1/2,1/7,2/3,2/6,3/4,3/5,7/8,7/11,8/9,8/10,
                    12/13,12/16,13/14,13/15}
  \draw[arc] (t\p) -- (t\q);
\draw[dfsprefix] (t1) -- (t12);
\node[key,text=Ared,anchor=east] (entrylabel) at (445,-59) {entry at $v_{12}$};
\draw[Ared!70,semithick] (337,-59) -- ([xshift=-4pt]entrylabel.west);
\node[head] at (0,-150) {(b)\quad Strongly connected components of $G[I]$};
\draw[arc] (276,-150) -- (294,-150);
\node[key] at (300,-150) {tree edge};
\draw[extra] (359,-150) -- (377,-150);
\node[key] at (383,-150) {non-tree edge};
\foreach \i/\l/\r/\c in {1/29/109/69,2/132/249/190.5,3/272/308/290,
                          4/341/377/359,5/410/446/428}{
  \draw[area] (\l,-169) rectangle (\r,-262);
  \node[component] at (\c,-251) {$C_{\i}$};
}
\foreach \i/\x in {12/45,16/93,13/148,14/233,11/290,10/359,9/428}
  \node[vertex] (g\i) at (\x,-201) {\i};
\node[vertex,entry] (g12) at (g12) {12};
\node[vertex] (g15) at (190.5,-226) {15};
\draw[arc] (g12) -- (g16);
\draw[arc] (g12) to[out=45,in=135] (g13);
\draw[arc] (g13) -- (g14);
\draw[arc] (g13) -- (g15);
\draw[extra] (g16) to[out=-135,in=-45] (g12);
\draw[extra] (g16) -- (g13);
\draw[extra] (g14) to[out=135,in=45] (g13);
\draw[extra] (g15) -- (g14);
\draw[extra] (g14) -- (g11);
\draw[extra] (g11) -- (g10);
\draw[extra] (g10) -- (g9);
\draw[extra] (g11) to[out=50,in=130] (g9);
\node[head] at (0,-284) {(c)\quad Longest path in the condensation};
\draw[chosen] (329,-284) -- (351,-284);
\node[key] at (357,-284) {selected edge};
\foreach \i/\x in {1/69,2/190.5,3/290,4/359,5/428}
  \node[contracted] (c\i) at (\x,-328) {$C_{\i}$};
\foreach \i/\j in {1/2,2/3,3/4,4/5}
  \draw[chosen] (c\i) -- (c\j);
\draw[arc] (c3.north) to[out=30,in=150] (c5.north);
\node[head] at (0,-366) {(d)\quad Lifted path from $s$};
\draw[arc] (228,-366) -- (247,-366);
\node[key] at (253,-366) {within an SCC};
\draw[chosen] (329,-366) -- (351,-366);
\node[key] at (357,-366) {between SCCs};
\foreach \i/\l/\r/\c in {1/29/109/69,2/132/249/190.5,3/272/308/290,
                          4/341/377/359,5/410/446/428}{
  \draw[area] (\l,-382) rectangle (\r,-429);
  \node[component] at (\c,-418) {$C_{\i}$};
}
\foreach \i/\x in {1/8,12/69,13/148,15/190.5,14/233,11/290,10/359,9/428}
  \node[vertex] (p\i) at (\x,-397) {\i};
\node[vertex,entry] (p12) at (p12) {12};
\node[inner sep=0pt,font=\small] at (8,-418) {$s$};
\draw[dfsprefix] (p1) -- (p12);
\foreach \p/\q in {13/15,15/14}
  \draw[arc] (p\p) -- (p\q);
\foreach \p/\q in {12/13,14/11,11/10,10/9}
  \draw[chosen] (p\p) -- (p\q);
\end{tikzpicture}}
\caption{Lifting a path in the condensation of $G[I]$ (Lemma~\ref{lem:segments}).
(a) The tree path from $s$ to $v_{16}\in C_1$ first enters $I=[9,16]$ at $e=v_{12}$. It stays in $I$ thereafter, so $e\in C_1$ since $C_1$ has no incoming edge from another SCC of $G[I]$.
(b) Contracting the shaded SCCs gives (c), with a longest path in bold.
(d) The lift takes $v_{12}\to v_{13}$, skipping $v_{16}$. Thus $v_{12}$ is both entry and exit of $C_1$. In $C_2$, the path $v_{13}\to v_{15}\to v_{14}$ joins entry to exit. The lift visits $r=5$ SCCs, so $r<B^2=16$ here. When $r>B^2$, the $r-1$ edges between SCCs alone give the required length.}
\label{fig:lift}
\end{figure}
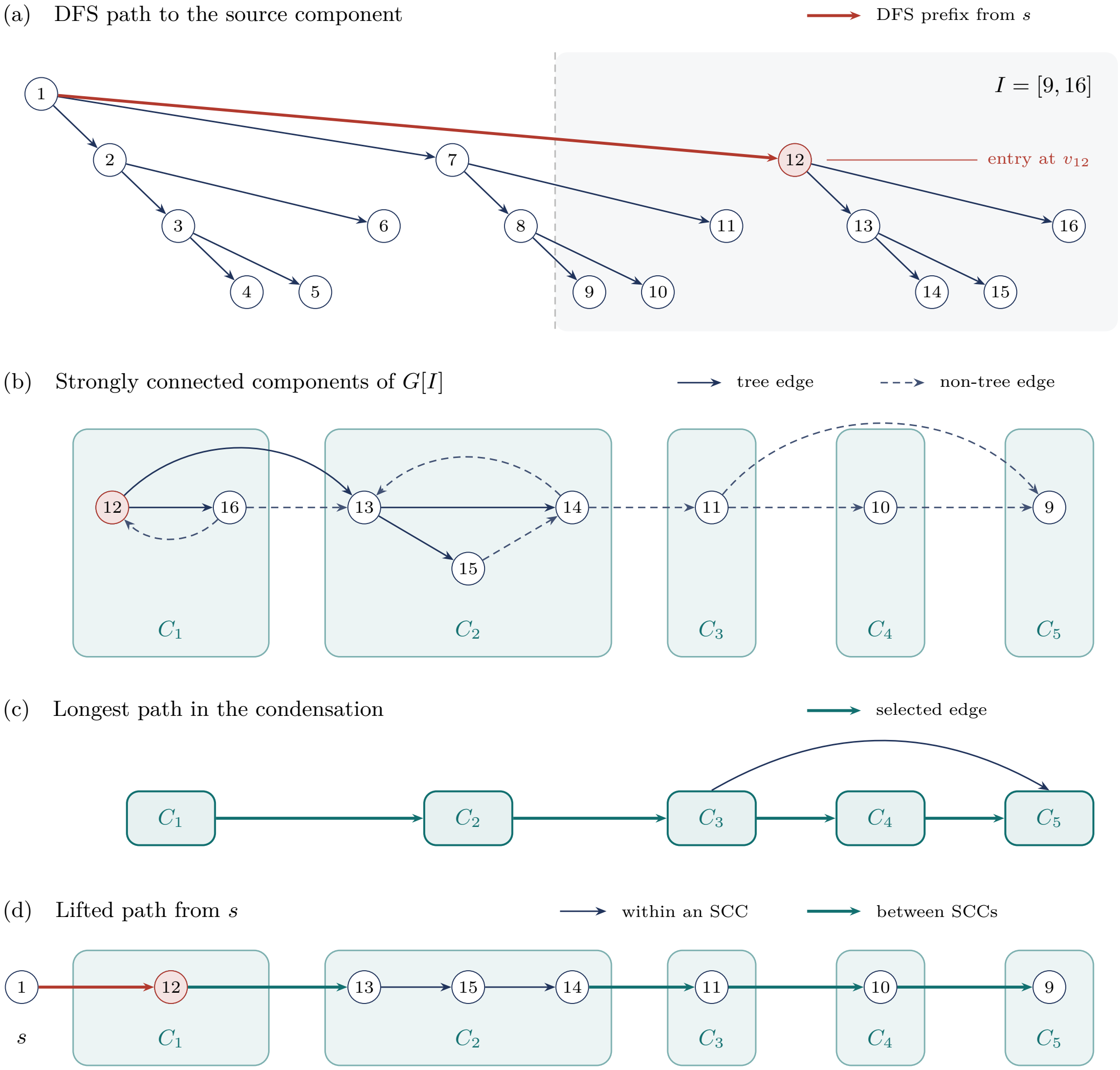

\begin{proof}
Tree edges are edges of $G$, so if some vertex has depth at least $B^2$ in the DFS tree, the tree path from $s$ to it contains a path from $s$ of length $B^2$, and we return that path.

Otherwise every vertex has depth at most $B^2-1$. Consider the DFS preorder $v_1,\dots,v_{|V|}$. The descendants of any vertex in the DFS tree occupy consecutive positions in the preorder. For $1\le i<|V|$, the \emph{cut} between positions~$i$ and~$i+1$ separates the positions $1,\dots,i$ (the left side) from $i+1,\dots,|V|$ (the right side), and an edge \emph{crosses} the cut if its endpoints lie on different sides.

\step{Few crossings per cut}
We claim that every simple path in $G$ crosses each cut at most $B^2$ times from left to right and at most $B^2+1$ times from right to left. Consider the cut between~$i$ and~$i+1$ and an edge $v_a\to v_c$ with $a\le i<c$. As $a<c$, DFS discovers $v_c$ after $v_a$; as it scans the edge $v_a\to v_c$ before it finishes $v_a$, it discovers $v_c$ before it finishes $v_a$, so $v_c$ is a descendant of $v_a$. The descendants of $v_a$ occupy consecutive positions containing $a$ and $c$, hence also $i+1$, so $v_a$ is a strict ancestor of $v_{i+1}$ (see Figure~\ref{fig:intervals}). There are at most $B^2-1$ strict ancestors of $v_{i+1}$, and distinct edges of a path have distinct tails, so a path crosses the cut from left to right less than $B^2$ times. Crossings alternate along a path, which gives the bound for crossings from right to left\footnote{This is a classical argument. It follows from Lemma~1 in~\cite{LT79} stating that if $v$ and $w$ are vertices of $G$ such that $v$ is before $w$ in the DFS preorder, then any path from $v$ to $w$ must contain a common ancestor of $v$ and $w$ in the DFS tree. It is also the zig-zag argument of de Oliveira Oliveira~\cite[proof of Theorem~4.1]{dOO13}.}.

\step{Few components per interval}
For each $I\in T$, compute by dynamic programming a path in the condensation of $G[I]$ (the acyclic digraph of its SCCs) that visits as many SCCs as possible. Suppose that it visits more than $B^2$ SCCs. Its first SCC $S$ has no incoming edge from another SCC of $G[I]$, since such an edge would extend the path. Follow the DFS tree path from $s$ to a vertex of $S$. Positions increase along this path, so once it enters $I$ it stays in $I$ until it reaches its target. Hence its first vertex $e$ in $I$ reaches $S$ within $G[I]$, which forces $e\in S$. Stop the tree path at $e$, and then pass through the SCCs of the condensation path in order (Figure~\ref{fig:lift}): lift each condensation edge to an edge of $G$, and connect successive entry and exit vertices by paths inside the SCCs. The result is a path from $s$, because the tree vertices before $e$ lie outside $I$ and the SCCs are disjoint. It has at least $B^2$ edges, one for each condensation edge, and we return it.

Otherwise, for every $I\in T$, every path in $G[I]$ visits at most $B^2$ SCCs of $G[I]$ and each SCC within a single segment, because a path that leaves an SCC cannot return to it.

\step{Avoiding the deleted vertices}
Fix $C\in\cC$ and $A\subseteq C$ with $|A|=B$. If $C\ne V$, choose $I\in T$ such that $C$ is an SCC of $G[I]$; if $C=V$, let $I=[1,|V|]$. In both cases $C\subseteq I$. Starting from $I$, repeatedly replace each interval that intersects $A$ and is not a singleton by its two children in $T$ (Figure~\ref{fig:intervals}). At each depth the intervals are disjoint, so at most $|A|=B$ of them are split, and since $T$ has height at most $\lceil\log n\rceil$, there are at most $B\lceil\log n\rceil\le B^2$ splits. Each split introduces one cut, between its two children. The final intervals partition $I$, and each of them either avoids $A$ or is a singleton contained in $A$.

Fix a path $P$ in $G[C\setminus A]$. An edge of $P$ whose endpoints lie in different final intervals crosses at least one of the at most $B^2$ cuts, namely the cut of the split at the lowest common ancestor of the two intervals in $T$. Each cut is crossed at most $2B^2+1$ times, so $P$ has at most $B^2(2B^2+1)$ such edges; summing over the cuts may count an edge many times, only weakening the bound. Hence $P$ splits into at most $1+B^2(2B^2+1)$ maximal segments, each lying in a single final interval $J$, and $J$ avoids $A$ because $P$ does. By the previous step, each of these segments visits at most $B^2$ SCCs of $G[J]$, and once the segment leaves an SCC, it never returns to it. Every such SCC $D$ belongs to $\cC$ since $J\in T$, and it avoids $A$ since $J$ does. Moreover $D\subseteq C$: $D$ meets $C$ because $P$ lies in $C$, $D$ is strongly connected in $G[J]\subseteq G[I]$, and $C$ is an SCC of $G[I]$ (for $C=V$ there is nothing to show). Altogether, $P$ is partitioned into at most $(1+B^2(2B^2+1))B^2 \le 4B^6$ segments, each contained in some $D\in\cC$ with $D\subseteq C\setminus A$.
\end{proof}


\section{The algorithm}\label{sec:algorithm}

Given the family \(\mathcal C\), we design an algorithm based on dynamic programming (DP) over the family $\cC$:
first check the easy cases (i.e., if $L < B$ or if Lemma~\ref{lem:segments} returns a long path) and then, given a DP subproblem whose optimum is at least $B$ edges,
use the partition property (Lemma~\ref{lem:segments}) to show that there is a transition by at least $B$ edges into a subproblem with a sufficiently long segment
of the optimal path for the current subproblem.

More precisely, the DP works on \emph{states} which are pairs $(C,x)$ with $C\in\cC$ and $x\in C$ (by Lemma~\ref{lem:family}, there are $O(n\log n)$ states). A \emph{transition} goes from a state $(C,x)$ to a state $(D,y)$ with $D\subsetneq C$ and $x\notin D$, and it is \emph{successful} if $G[(C\setminus D)\cup\{y\}]$ contains an $x$--$y$ path with at least $B$ edges. The algorithm works as follows:
\begin{enumerate}[label=\arabic*.,leftmargin=*]
\item Using Lemma~\ref{lem:short}, decide whether $L\ge B$. If not, return the path of length $L$ found there.
\item Compute $\cC$ (Lemma~\ref{lem:family}) and apply Lemma~\ref{lem:segments}. If it finds a path from $s$ of length at least $B^2$, return it. 
\item Otherwise, for every state $(C,x)$ in order of increasing set size, we compute a path $W(C,x)$ from $x$ in $G[C]$, using the following two steps, where we use $d(C,x)$ for the length of $W(C,x)$:
\begin{itemize}[leftmargin=*]
\item \emph{Initialization.} Let $W(C,x)$ be a deepest root-to-vertex path in a breadth-first search (BFS) tree of $G[C]$ rooted at $x$. Then $d(C,x)\ge\dist_{G[C]}(x,v)$ for every vertex $v$ reachable from $x$ in $G[C]$.
\item \emph{Transitions.} For every transition from $(C,x)$ to some $(D,y)$, use Lemma~\ref{lem:flp} to search for an $x$--$y$ path $P$ with at least $B$ edges in $G[(C\setminus D)\cup\{y\}]$. If one is found, then $P$ and $W(D,y)$ share only the vertex $y$, because $P$ meets $D$ only in $y$ and $W(D,y)$ lies in $D$. So their concatenation is a path from $x$ in $G[C]$, and it replaces $W(C,x)$ if it is longer.
Here we use that paths $W(D,y)$ for all $D\subsetneq C$ are final since sets are processed in order of increasing size.
\end{itemize}
After processing all states, return \(W(V,s)\).
\end{enumerate}

Observe that stored lengths only increase, so the bound from the initialization remains valid, and every successful transition from $(C,x)$ to $(D,y)$ gives $d(C,x) \ge B+d(D,y)$.

\step{Time complexity}
Lemmas~\ref{lem:short}, \ref{lem:family} and~\ref{lem:segments} take time $2^{O(B)}n^{O(1)}$. There are $O(n\log n)$ states and at most one search per ordered pair of states, each taking $2^{O(B)}n^{O(1)}$ time by Lemma~\ref{lem:flp}. So, total time is $2^{O(B)}n^{O(1)}$.

\section{Analysis}\label{sec:analysis}

For a state $(C,x)$, let $M(C,x)$ be the largest number of \emph{vertices} of a path from $x$ in $G[C]$; the algorithm never computes $M$. As in the undirected analysis of Björklund and Husfeldt~\cite[Lemmas~2--3, especially~(2)]{BH02} and of Björklund~\cite[Section~2.2.2, (2.1)]{Bj03}, we identify a successor state that preserves a large part of the optimum. Its transition need not be the one that supplied the stored path. Gabow~\cite[Lemma~4.1]{Gab04} similarly tracks surviving segments of an optimal cycle.

\begin{lemma}\label{lem:step}
Suppose the algorithm reaches Step~3. For each $(C,x)$ with $d:=d(C,x)<B^2$ and $M:=M(C,x)>B$, there exists a successful transition to a state $(D,y)$ with $d(D,y)\le d-B$ and $M\le B+4B^8M(D,y)$.
\end{lemma}

\begin{figure}[t]
\centering
\scalebox{0.9}{\begin{tikzpicture}[x=1cm,y=1cm,>={Stealth[length=4.5pt,width=3.5pt]},
  hv/.style={circle,fill=navy,inner sep=0pt,minimum size=4.5pt},
  qv/.style={circle,fill=tealc,inner sep=0pt,minimum size=4.5pt},
  mk/.style={circle,draw=navy,fill=white,semithick,inner sep=0pt,minimum size=7.5pt},
  av/.style={rounded corners=1.5pt,draw=Ared,fill=Ared!14,semithick,inner sep=0pt,minimum size=7.5pt},
  fe/.style={->,navy,semithick},
  qe/.style={->,tealc,semithick},
  sub/.style={->,navy!80,semithick,decorate,
    decoration={snake,amplitude=0.6pt,segment length=6.5pt,post length=5pt}},
  hl/.style={tealc!28,line width=7pt,line cap=round,line join=round},
  setC/.style={draw=navy!40,fill=navy!3,semithick},
  setD/.style={draw=tealc!55,fill=tealc!8,semithick},
]
\path[setC] (0,0) ellipse (5.4 and 3.6);
\begin{scope}
  \clip (0,0) ellipse (5.4 and 3.6);
  \path[setD] (-3.6,-4) .. controls (-3.3,2.75) and (3.45,2.75) .. (3.75,-4) -- cycle;
\end{scope}
\draw[navy!40,semithick] (0,0) ellipse (5.4 and 3.6);
\node[font=\small] at (4.35,3.25) {$C$};
\node[text=tealc,font=\small] at (2.05,0.6) {$D$};
\draw[hl] (0.05,0.72) -- (0.75,0.1) -- (1.5,-0.5) -- (2.2,-1.35) -- (1.45,-2.3)
  -- (0.3,-1.05) -- (-1.45,-1.6) -- (-1.0,-2.2) -- (-0.45,-2.5) -- (0.0,-2.05)
  -- (0.45,-2.5) -- (0.9,-2.1);
\node[av] (a1) at (-3.3,2.0) {};
\node[av] (a2) at (-2.70,2.22) {};
\node[av] (a3) at (-1.35,2.50) {};
\node[av] (a4) at (-0.75,2.55) {};
\path (a2.center) -- (a3.center)
  node[midway,sloped,text=navy,inner sep=1pt] (adots) {$\cdots$};
\node[hv] (y)  at (0.05,0.72) {};
\node[qv] (q1) at (0.75,0.1) {};
\node[qv] (q2) at (2.2,-1.35) {};
\node[qv] (q3) at (0.3,-1.05) {};
\node[qv] (q4) at (-2.55,-1.9) {};
\node[mk] (u)  at (-2.3,-0.9) {};
\node[hv] (h1) at (-1.65,-0.85) {};
\node[mk] (v)  at (-1.45,-1.6) {};
\node[hv] (r1) at (-1.0,-2.2) {};
\node[hv] (r2) at (-0.45,-2.5) {};
\node[hv] (r3) at (0.0,-2.05) {};
\node[hv] (r4) at (0.45,-2.5) {};
\node[hv] (r5) at (0.9,-2.1) {};
\node[mk] (m1) at (1.45,-2.3) {};
\node[hv] (h6) at (1.45,-1.4) {};
\node[mk] (m2) at (1.5,-0.5) {};
\node[hv] (h7) at (2.0,-0.2) {};
\foreach \a/\b in {a1/a2,a2/adots,adots/a3,a3/a4}
  \draw[fe] (\a) -- (\b);
\draw[sub] (a4) .. controls (1.2,2.75) and (3.6,2.6) .. (3.55,1.7)
               .. controls (3.45,1.15) and (0.35,1.75) .. (y);
\draw[sub] (y) .. controls (-0.9,1.45) and (-3.6,1.6) .. (-4.1,0.3)
               .. controls (-4.5,-0.8) and (-3.3,-0.95) .. (u);
\foreach \a/\b in {u/h1,h1/v,v/r1,r1/r2,r2/r3,r3/r4,r4/r5,r5/m1,m1/h6,h6/m2,m2/h7}
  \draw[fe] (\a) -- (\b);
\draw[sub] (h7) .. controls (3.1,0.25) and (3.9,-0.2) .. (3.95,-1.6);
\foreach \a/\b in {y/q1,q1/m2,m2/q2,q2/m1,m1/q3,q3/v,v/q4,q4/u}
  \draw[qe] (\a) -- (\b);
\node[left=3pt of a1] {$x$};
\node[text=Ared,font=\small] at (-2.05,2.85) {$A$};
\node[font=\small] at (3.95,2.05) {$F'$};
\node[left=3pt of y] {$y$};
\node[text=tealc,font=\small] at (0.65,0.55) {$Q$};
\node[above left=0pt and -5pt of u] {$u$};
\node[above right=-1pt and 0pt of v] {$v$};
\node[text=navy,font=\small] at (-1.9,-0.55) {$H$};
\node[text=navy,font=\small] at (-0.45,-2.85) {$R$};
\begin{scope}[shift={(5.9,2.6)},every node/.style={font=\scriptsize}]
  \node[av] (la) at (0,0) {};
  \node[anchor=west] at (0.25,0) {vertex in $A$};
  \node[mk] at (0,-0.45) {};
  \node[anchor=west] at (0.25,-0.45) {mark};
  \draw[hl,line width=5pt] (-0.15,-0.9) -- (0.15,-0.9);
  \node[anchor=west] at (0.25,-0.9) {$Q$ to $v$, then $R$};
  \draw[sub] (-0.25,-1.35) -- (0.2,-1.35);
  \node[anchor=west] at (0.25,-1.35) {subpath of $F$};
\end{scope}
\end{tikzpicture}}
\caption{Notation in the proof of Lemma~\ref{lem:step}. The first $B$ vertices of the path $F$ from $x$ form the set $A$. Only the first two and last two vertices of $A$ are shown. Since $y$ is the first vertex of $F$ in~$D$, the prefix of $F$ ending at $y$ witnesses the transition to $(D,y)$. The segment $H$ of $F'$ lies in $D$ and starts at~$u$. The shortest path $Q$ in $G[D]$ from $y$ to $u$ meets $H$ in four marks. The highlighted path follows $Q$ from $y$ to the mark~$v$, and then the piece $R$ of $H$ that starts at $v$ and ends just before the next mark along~$H$.}
\label{fig:marks}
\end{figure}
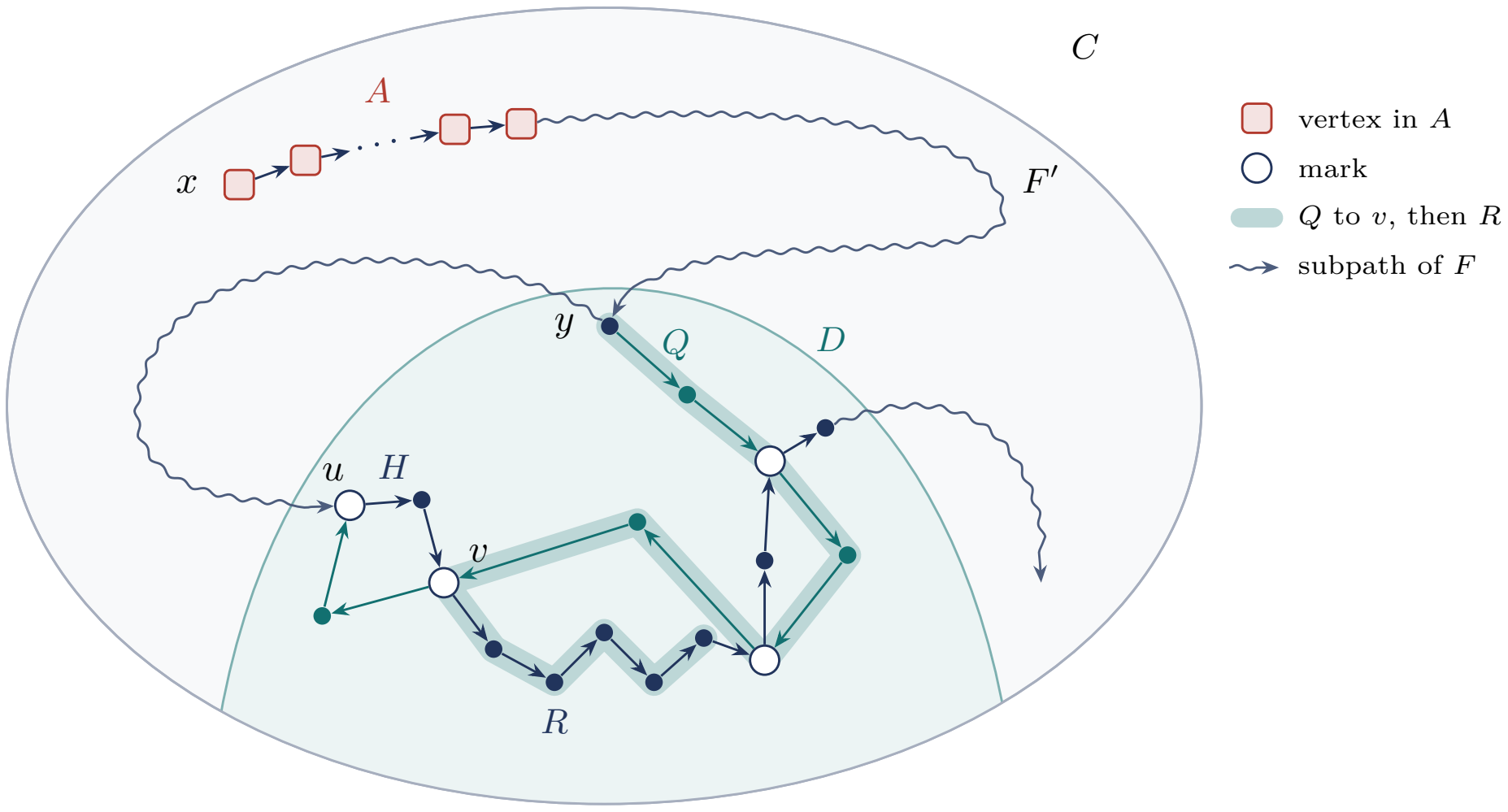


\begin{proof}
Let $F$ be a path from $x$ in $G[C]$ with $M$ vertices, let $A$ be the set of its first $B$ vertices, and let $F'$ be the rest of $F$, a path in $G[C\setminus A]$ with $M-B\ge1$ vertices. Since Step~2 did not return a long path, Lemma~\ref{lem:segments} guarantees that $F'$ can be partitioned into at most $4B^6$ segments, each contained in a member of $\cC$ that is a subset of $C\setminus A$. Let $H$ be such a segment with the most vertices, so that $|V(H)|\ge(M-B)/(4B^6)$, and let $D\in\cC$ satisfy $V(H)\subseteq D\subseteq C\setminus A$. In particular $D\subsetneq C$, and $x\notin D$ because $x\in A$.

\step{The transition}
Let $y$ be the first vertex of $F$ in $D$. The prefix of $F$ that ends at $y$ avoids $D\setminus\{y\}$, and it has at least $B$ edges, because its first $B$ vertices lie in $A$ and $A\cap D=\emptyset$. This prefix witnesses a successful transition to $(D,y)$. The algorithm tests every such pair without knowing $F$ or $A$. Even if it finds a different prefix or stores a different path, $d\ge B+d(D,y)$ by Section~\ref{sec:algorithm}.

\step{The path continuation}
Finally, we give a lower bound on $M(D, y)$ in terms of $M = M(C, x)$.
After $y$, the path $F$ may leave $D$ and return later to traverse $H$, and our plan is to reach $H$ from $y$ inside $D$ instead. (This adapts the second half of the proof of~\cite[Lemma~4]{BHK04}; here Lemma~\ref{lem:segments} supplies $H$, and the BFS initialization bounds the length of the connecting path.) Since $x\in V\setminus D$, we have $D\ne V$, so $G[D]$ is strongly connected by Lemma~\ref{lem:family}. Let $Q$ be a shortest path in $G[D]$ from $y$ to the first vertex of $H$. By the initialization, $|V(Q)|\le d(D,y)+1\le d-B+1\le B^2$; this is where we use $d<B^2$.

Call the vertices of $H$ that lie on $Q$ \emph{marks}; the first vertex of $H$ is a mark. Cut $H$ into pieces, each starting at a mark and ending just before the next mark along $H$, or at the end of $H$ (Figure~\ref{fig:marks}). There are at most $|V(Q)|\le B^2$ marks, hence at most $B^2$ pieces, so some piece $R$ has $|V(R)|\ge|V(H)|/B^2$. Follow $Q$ from $y$ to the first vertex of $R$, which is a mark and so lies on $Q$, and then follow $R$. All vertices of $R$ after its first one avoid $Q$, so this is a path from $y$ in $G[D]$ with at least $|V(R)|$ vertices. Therefore,
$M(D,y) \ge |V(H)|/B^2 \ge (M-B)/(4B^8)$, from which it follows $M\le B+4B^8M(D,y)$.
\end{proof}

\begin{proof}[Proof of Theorem~\ref{thm:main}]
The running time was bounded in Section~\ref{sec:algorithm}. If $L<B$, the algorithm returns a path of length $L$. Since $L+1\le n$, we have $\log(L+1)\le\log n\le B\le B\log B$, and hence $B^2 \ge (B\log(L+1))/\log B$. So a path of length at least $B^2$ suffices; this covers a path returned by Lemma~\ref{lem:segments}, and the case $d(V,s)\ge B^2$.

It remains to consider $L\ge B$ and $d:=d(V,s)<B^2$. We show that $d\ge B\log(L+1)/(12\log B)$. Let $a:=4B^8\ge2$ and $(C_0,x_0):=(V,s)$. We define a sequence of states $(C_i, x_i)$, using $d_i:=d(C_i,x_i)$ and $M_i:=M(C_i,x_i)$, as follows: As long as $M_i>B$, let $(C_{i+1},x_{i+1})$ be the state given by Lemma~\ref{lem:step} for $(C_i,x_i)$. Then $d_{i+1}\le d_i-B$, so $d_i\le d-iB<B^2$ and Lemma~\ref{lem:step} applies at every step. Since $d_i\ge0$, this stops after some number $r\le q:=\lfloor d/B\rfloor$ of steps with $M_r\le B$, and $M_i\le B+aM_{i+1}$ for all $i<r$. Unrolling these inequalities gives
\begin{equation}\label{eq:unroll}
M_0\ \le\ B\sum_{j=0}^{r-1}a^j+a^rM_r\ \le\ B\sum_{j=0}^{q}a^j\ \le\ 2B\,a^q,
\end{equation}
where the last step uses $\sum_{j=0}^{q}a^j=a^q\sum_{j=0}^{q}a^{-j}\le2a^q$ for $a\ge2$.

Now $M_0=M(V,s)=L+1>B$, so $r\ge1$ and hence $d\ge B$. Taking logarithms in~\eqref{eq:unroll}, and using $q\le d/B$, $d/B\ge1$ and $\log B\ge1$, we have
\[
\log(L+1)\ \le\ \log(2B)+\frac dB\log(4B^8)\ =\ 1+\log B+\frac dB\,(2+8\log B)\ \le\ \frac dB\,(3+9\log B)\ \le\ \frac{12\,d\log B}{B}.
\]
Thus $d\ge B\log(L+1)/(12\log B)$. Since $B^2 \ge (B\log(L+1))/\log B$, it follows that in every case the algorithm returns a path of length at least $\min\{L,\ \frac1{12}B\log(L+1)/\log B\}$.
\end{proof}

\section{Lower bounds}\label{sec:lowerbounds}
We briefly discuss the tightness of our result;
all lower bounds here concern deterministic polynomial-time algorithms. Unless $\mathrm{P}=\mathrm{NP}$, no $n^{1-\varepsilon}$-approximation exists for fixed $0<\varepsilon<1$~\cite{BHK04}. Under the Exponential Time Hypothesis (ETH)~\cite{IP01}, the same work rules out a guarantee of $\Omega(f(n)\log^2 n)$ edges on Hamiltonian digraphs for any nondecreasing, polynomial-time computable $f\in\omega(1)$.
However, recent preprints~\cite{OAI26,Cla26} report subexponential algorithms for 3-SAT, refuting ETH.


We instead show that our approximation is almost tight under the weaker Satisfiability Hypothesis (SH) of Stearns and Hunt~\cite{SH90}, equivalent to Weak ETH~\cite{MIT26}. SH rules out solving 3-SAT in time $\exp(O(t^{1-\delta}))$ for fixed $\delta>0$, where $t$ counts variables plus clauses~\cite[Lemma~2.1]{MIT26}. We follow the reduction in Chapter~3 of~\cite{Bj03}. First note that for fixed $\varepsilon>0$, a deterministic polynomial-time guarantee of $\Omega(\log^{2+\varepsilon}n)$ edges on Hamiltonian digraphs would give at least $\log^{2+\delta}n$ edges for any rational $0<\delta<\varepsilon$ and all large $n$. Given a 3-SAT instance, the reduction in \cite[Lemma~6]{Bj03} produces an instance of
Monotone 1-in-3-SAT with $O(t)$ variables and $O(t)$ clauses.
Hence the graph for the restricted two-path problem in the proof of
\cite[Lemma~7]{Bj03} has $h=O(t)$ vertices.
Taking $b=\lceil(4h)^{1/(1+\delta)}\rceil$, the construction gives
a digraph on $N=(2^b-1)h$ vertices.
In the yes-case it has a Hamiltonian cycle, whereas in the no-case
every path has at most $(4b-5)h < 4bh \le b^{2+\delta}
\le (\log N)^{2+\delta}$ edges \cite[Lemma~5]{Bj03}.
For sufficiently large $N$, the assumed guarantee therefore distinguishes
the two cases in time polynomial in $N$.
This would solve 3-SAT in time $\exp(O(t^{1/(1+\delta)}))$,
contradicting SH since $1/(1+\delta)=1-\delta/(1+\delta)<1$.
As a Hamiltonian digraph on $n$ vertices has optimum $n-1$,
SH thus excludes an $O(n/\log^{2+\varepsilon} n)$-approximation.

Moreover, we show that for fixed rational $0<\alpha<1$, SH rules out a guarantee of $\Omega(\log^{2+\varepsilon}n)$ edges on strongly connected digraphs even when the optimum $L^*=\lfloor n^\alpha\rfloor$ and an optimal start are given. Take a digraph $H$ on $m\ge3$ vertices with a Hamiltonian cycle. Set $n=\lceil m^{1/\alpha}\rceil$ and join $n-m$ new leaves in both directions to a single vertex of $H$. This polynomial-time construction preserves strong connectivity. From any leaf we can enter $H$ and follow $m-1$ edges of the cycle. A path with two leaves has just two edges, so every longer path, wherever it starts, loses at most one edge on restriction to $H$. Hence $L^*=m=\lfloor n^\alpha\rfloor$ since $m\le n^\alpha<(m^{1/\alpha}+1)^\alpha<m+1$. A guarantee of $\Omega(\log^{2+\varepsilon}n)$ edges would therefore give $\Omega(\log^{2+\varepsilon}m)$ edges in $H$. On this class SH excludes a ratio of $O(n^\alpha/\log^{2+\varepsilon}n)$, while Corollary~\ref{cor:main} achieves $O(n^\alpha\log\log n/\log^2 n)$.

\section{Conclusions and Open Problems}\label{sec:conclusions}

We presented a deterministic $O(n \log\log n / \log^2 n)$-approximation of \LDP{} which works for any digraph.
Furthermore, any improvement (by a deterministic algorithm in polynomial time) by an $\Omega(\log^\varepsilon n)$ factor for a fixed $\varepsilon > 0$ would yield a significantly better asymptotic complexity upper bound for 3-SAT and in particular, show that the Satisfiability Hypothesis of~\cite{SH90} is (also) false.

Our main tool is a family $\mathcal{C}$ of total size $O(n\log n)$,
consisting of the set of vertices reachable from $s$ and the vertex
sets of the strongly connected components of the subgraphs induced
by intervals obtained by recursively bisecting the DFS preorder
from $s$ (Section~3). This family and its partition property
(Lemma~6) may be of independent interest.

Whether the \(\log\log n\) factor can be removed remains open. The lower bound under the Satisfiability Hypothesis does not exclude such an improvement.


\paragraph{AI disclosure.}
The first author had worked on this problem during two distinct periods, in 2023 and 2025, but an obstacle was reached on both occasions. Several observations from then are incorporated in the current paper, but the breakthrough (and, especially, ideas in Section~\ref{sec:family}) became possible with critical assistance from AI. 

More specifically, OpenAI’s GPT-6.2 Astra and GPT-6.3 Astra were used in deriving the proof. Anthropic’s Claude Fable 5.2, Opus 5.5, and Google’s Gemini Neon were used to check the result and polish the write-up.

\end{document}